\documentclass[aps,preprint,groupedaddress]{revtex4} 
\usepackage{amssymb}
\pdfoutput=1
\pdfoutput=1
\pdfoutput=1
\pdfoutput=1
\pdfoutput=1
\usepackage{amsmath}
\usepackage{amssymb}
\usepackage{graphicx}
\usepackage{subfigure}
\usepackage{color}
\usepackage{mathrsfs}
\usepackage[normalem]{ulem}
\usepackage[dvipsnames]{xcolor}

\usepackage[breaklinks=true,colorlinks=true]{hyperref}
\hypersetup{colorlinks=true,citecolor=blue,linkcolor=blue,urlcolor=blue}

\usepackage[utf8]{inputenc}

\begin{document}
\immediate\write16{<<WARNING: LINEDRAW macros work with emTeX-dvivers
                    and other drivers supporting emTeX \special's
                    (dviscr, dvihplj, dvidot, dvips, dviwin, etc.) >>}

\title{$K$-oscillons from $Q$-balls}

\author{E. da Hora$^{1,2}$}


\author{L. Pereira$^{1}$}

\author{Fabiano C. Simas$^{1,3}$}


\affiliation{$^{1}$Programa de Pós-graduação em Física, Universidade Federal do Maranhão, 65080-805, São Luís, Maranhão, Brazil.\\$^{2}$Coordenação do Curso de Bacharelado Interdisciplinar em Ciência e Tecnologia, Universidade Federal do Maranhão,  65080-805, São Luís, Maranhão, Brazil.\\$^{3}$Coordenação do Curso de Física-Bacharelado, Universidade Federal do Maranhão, 65080-805, São Luís, Maranhão, Brazil.}

 
\begin{abstract}

We study the oscillon/$Q$-ball relation in a model with non-standard kinematics. The dynamics is now defined via a generalizing function that depends on the canonical kinetic term. We apply the \textit{Renormalization Group Perturbation Expansion} (RGPE), from which we demonstrate that the oscillon/$Q$-ball connection still holds even in the presence of non-trivial kinematics. We confirm that our result captures the numerical evolution of a generalized oscillon in the small-amplitude regime and reproduces the amplitude modulations that take place for excited initial states. We apply a higher order RGPE to deal with the case in which the original approach mutes, from which we find an oscillon/$Q$-ball relation that now belongs to a different universality class. We use it to map the evolution of generalized oscillons in connection to an exotic $\phi^6$-potential.


\end{abstract}


\maketitle

\section{Introduction} \label{secI}

Oscillons are spatially localized quasi-periodic solutions that emerge in some nonlinear field models \cite{d1,d2,d3,d4,d5,d6,d7,d8,d10,d11,d12,d13}. They have found applications that range from cosmology \cite{d14,d15,d16,d17,d18,d19,d20} to condensed matter \cite{d21} and electroweak models \cite{d22,d23}.

These configurations present interesting aspects that still claim for a clear explanation. An example is their prolonged longevity, whose duration suggests a stabilizing mechanism that remains a mystery. Also, amplitude modulations that take place during the evolution of initially excited oscillons need to be clarified.

Attempts to study oscillons lifetime include a possible connection between these configurations and a $Q$-ball field. The idea is that the stabilizing mechanism may be based on the approximately conserved $U(1)$ charge of $Q$-balls \cite{d28,d29,d30,d31}. Detailed description of $Q$-balls can be found in Refs. \cite{d24,d25,d26,d27}.

Moreover, while non-excited oscillons possess one fundamental frequency only, initially excited ones perform amplitude modulations that indicate the emergence of an additional frequency whose origin remains unknown. In such a context, Fodor et al. have studied unmodulated oscillons by means of an approximation technique, see Ref. \cite{d32}. In addition, Blaschke et al. have proposed that amplitude modulations may appear from a mutual interaction between two unmodulated oscillons, see Ref. \cite{d33}.

More recently, Blaschke et al. have applied the \textit{Renormalization Group Perturbation Expansion} (RGPE) to study $(1+1)$-dimensional oscillons in the presence of a generic potential, see Refs. \cite{prl,prd}. As a result, they have demonstrated not only that small-amplitude oscillations are generated from a non-trivial combination that involves a $Q$-ball field, but also that such oscillon/$Q$-ball relation captures the numerical evolution of a standard oscillon very precisely, including the modulated profile inherent to excited initial states. Additional details on RGPE can be found in Refs. \cite{d34,d35}.

Our manuscript aims to contribute to the study of oscillons by considering them in a more general scenario. Specifically, we work with a model whose kinetic sector includes non-standard terms. In such a highly nonlinear background, the so-called \textit{K-oscillons} were first investigated by Amin, see Ref. \cite{amin}. The oscillon/$Q$-ball relation has also been investigated in a model whose kinetic term is multiplied by a field-dependent generalizing function $f(\phi)$, see Ref. \cite{horasimas}. Here, in contrast, the generalization depends on the canonical kinetic term itself, via $K(Y)$. In this context, we apply the RGPE to verify not only whether the oscillon/$Q$-ball relation still holds in the presence of generalized kinematics, but also if it is capable of capturing the evolution of a non-canonical oscillon, including amplitude modulations that may eventually appear.

To present our results, this manuscript is organized as follows: In Sec. II, we introduce the generalized model, important definitions and conventions. We apply a third order RGPE, and detail the obtainment of the corresponding oscillon/$Q$-ball relation. We use it to explore two effective scenarios, from which we verify that it captures the numerical evolution of a non-standard small-amplitude oscillon and reproduces the amplitude modulations that take place for an excited initial state. Then, in Sec. III, we argue that generalized kinematics itself is sufficient to support the oscillon/$Q$-ball relation. We corroborate this conclusion by studying the simplest $\phi^2$-potential. We also extend our analysis to include novel contributions. In this sense, we apply a fifth order RGPE, which leads to an oscillon/$Q$-ball connection that now belongs to a different universality class. We use it to explore an exotic $\phi^6$-scenario whose generalized oscillons do not perform amplitude modulations. In Sec. IV, we end our manuscript by presenting our final comments and perspectives.



\section{Main developments} \label{secII}

\subsection{$K$-oscillons from $Q$-balls} \label{subsecII}

We focus on a $(1+1)$-dimensional model that describes a single real scalar field $\phi(x,t)$. Its kinematics is enlarged to include non-standard contributions. The Lagrange density is%
\begin{equation}
\mathcal{L}=K\left( Y \right)  -V\left( \phi \right) \text{.}\label{gg1}
\end{equation}
Here, $K$ represents a generalizing function to be chosen adequately later. It depends solely on the canonical kinetic term, i.e. $Y=\frac{1}{2} \partial _{\mu }\phi \partial ^{\mu }\phi$. In this sense, $K\left( Y \right)=Y$ leads to usual kinematics. Naturally, $V\left( \phi \right)$ is the potential that defines the scalar-matter self-interaction.

We aim to determine whether the oscillon/$Q$-ball relation exists in the presence of non-standard kinematics. To achieve this goal, we implement the RGPE. So, we first introduce the variable%
\begin{equation}
\theta =Qx-\Omega t\text{,}
\end{equation}%
where we choose $\Omega ^{2}=1+Q^{2}$, for simplicity.

In terms of $\theta$, the equation of motion (EoM) that comes from (\ref{gg1}) assumes the form%
\begin{equation}
K_{Y}\frac{%
d^{2}\phi }{d\theta ^{2}}+K_{YY}\left( \frac{d\phi }{d\theta }\right) ^{2}%
\frac{d^{2}\phi }{d\theta ^{2}}=-V_{\phi }\text{,}  \label{gceom0xxx}
\end{equation}%
with $K_{Y}=dK/dY$, $V_{\phi }=dV/d\phi$ and so on. Here, we have adopted $\eta^{\mu \nu}=$ diag$(+~-)$ for the Minkowski metric.

Now, we specify the potential. It is assumed to have a minimum at $\phi=0$ such that the oscillon is supposed to oscillate around this state. Without loss of generality, the field mass is chosen as $1$. In this case, we write the general potential as%
\begin{equation}
V\left( \phi \right) = \frac{\phi ^{2}}{2}
-\sum_{n=3}^{N_V}\frac{a_n\phi^n}{n}\text{ ,}\label{gg4}
\end{equation}%
where the $a_{n}$'s are real coefficients to be fixed according to the particular model.

We also need to designate the generalizing function $K(Y)$ itself. Here, it is important to allow for eventual restoration of the canonical results. With this aim in mind, we propose%
\begin{equation}
K\left( Y\right) =Y+\sum_{n=2}^{N_K}\frac{f_n Y^n}{n}\text{.}\label{gg5}
\end{equation}%
Here, the real parameters $f_n$'s modulate the non-canonical effects.

Moreover, we approximate the oscillon field by means of a small-amplitude perturbation expansion, i.e.%
\begin{equation}
\phi \left( \theta \right)= \sum_{n=1}^{N_{\phi}} \varepsilon^n \phi _{n} \text{ ,}  \label{epx1}
\end{equation}%
where $\varepsilon$ stands for a book-keeping parameter, while the $\phi _{n}$'s are components to be determined analytically.

In Eqs. (\ref{gg4}), (\ref{gg5}) and (\ref{epx1}), the constants $N_V$, $N_K$ and $N_{\phi}$ are truncation parameters to be chosen accordingly. To attain our main purpose, it is sufficient to choose $N_V=6$, $N_K=3$ and $N_{\phi}=5$. In such a scenario, {\textit{up to the third order in $\varepsilon$}}, Eq. (\ref{gceom0xxx}) provides%
\begin{equation}
\frac{d^{2}\phi _{1}}{d\theta ^{2}}+\phi _{1}=0\text{,}  \label{ep1x0_yaa}
\end{equation}%
\begin{equation}
\frac{d^{2}\phi _{2}}{d\theta ^{2}}+\phi _{2}=a_{3}\phi _{1}^{2}\text{,}
\label{ep2x0_yaa}
\end{equation}%
\begin{equation}
\frac{d^{2}\phi _{3}}{d\theta ^{2}}+\phi _{3}+\frac{3f_{2}}{2}\left( \frac{%
d\phi _{1}}{d\theta }\right) ^{2}\frac{d^{2}\phi _{1}}{d\theta ^{2}}%
=2a_{3}\phi _{1}\phi _{2}+a_{4}\phi _{1}^{3}\text{,}  \label{ep3x0_yaa}
\end{equation}%
whose solutions are%
\begin{equation}
\phi _{1}\left( \theta \right) =A_{0}e^{i\theta }+\text{c.c.,}  \label{sp1x0_yaa}
\end{equation}
\begin{equation}
\phi _{2}\left( \theta \right) =-\frac{a_{3}}{3}A_{0}^{2}e^{2i\theta
}+a_{3}\left\vert A_{0}\right\vert ^{2}+\text{c.c.,}  \label{sp2x00_yaa}
\end{equation}%
\begin{equation}
\phi _{3}\left( \theta \right) =\alpha
A_{0}^{3}e^{3i\theta }+\beta \left\vert A_{0}\right\vert ^{2}A_{0}\mathcal{S}%
e^{i\theta }+\text{c.c..}  \label{sp3x0_yaa}
\end{equation}%
Here, we have assumed that all integration constants vanish, for simplicity. Also, ``c.c." indicates complex conjugated terms.

We discuss some properties of the solutions above. First, despite the non-usual kinematics, Eqs. (\ref{ep1x0_yaa}) and (\ref{ep2x0_yaa}) retain the canonical structure. So, the solutions to $\phi _{1}$ and $\phi _{2}$ assume exactly the standard form, i.e. Eqs. (\ref{sp1x0_yaa}) and (\ref{sp2x00_yaa}), respectively.

Therefore, the generalized kinematics affects only the third component. Even in this case, $\phi_3$ still admits an analytical solution, i.e. Eq. (\ref{sp3x0_yaa}). Remarkably, it presents the same standard mathematical structure too. The novelty lies in the parameters $\alpha$ and $\beta$. They are now rescaled in comparison to the usual result. In particular, the contribution due to the non-trivial kinematics enters their definitions as%
\begin{equation}
\alpha =\frac{a_{3}^{2}}{12}-\frac{a_{4}}{8}+\frac{3f_{2}}{16}%
\text{,}  \label{anaa}
\end{equation}
\begin{equation}
\beta =\frac{10a_{3}^{2}}{3}+3a_{4}+%
\frac{3f_{2}}{2}\text{,}  \label{bnaa}
\end{equation}%
respectively.

In other words, generalized kinematics surprisingly preserves the canonical structure of the approximate oscillon obtained analytically. That is, despite the highly nonlinear background introduced by the generalization, the novel kinetic term induces a rescaling on the parameters of the effective solution.

In Eq. (\ref{sp3x0_yaa}), $\mathcal{S}$ represents the {\textit{secular term}}. It depends on both $\theta$ and $\overline{\theta }$, with $\overline{\theta} =\Omega x-Qt$. Its form must be obtained from%
\begin{equation}
\frac{\partial
^{2}\mathcal{S}}{\partial \theta ^{2}}-\frac{\partial ^{2}\mathcal{S}}{%
\partial \overline{\theta }^{2}}+2i\frac{\partial \mathcal{S}}{\partial
\theta }=1\text{,}  \label{fe_0x_y1}
\end{equation}
whose solution is not unique. Such a non-uniqueness reflects the absence of physical meaning. So, the secular term may be seen just as a mathematical artifact to be removed from the oscillon profile by means of renormalization.

Up to the third order, we write the \textit{bare} solution (\ref{epx1}) as%
\begin{equation}
\phi _{B}\left( \theta \right) =\varepsilon A_{0}e^{i\theta }-\varepsilon
^{2}\frac{a_{3}}{3}A_{0}^{2}e^{2i\theta }+\varepsilon ^{2}a_{3}\left\vert
A_{0}\right\vert ^{2}+\varepsilon ^{3}\alpha A_{0}^{3}e^{3i\theta
}+\varepsilon ^{3}\beta \left\vert A_{0}\right\vert ^{2}A_{0}\mathcal{S}%
e^{i\theta }+\text{c.c.,} \label{bs}
\end{equation}%
where we have used Eqs. (\ref{sp1x0_yaa}), (\ref{sp2x00_yaa}) and (\ref%
{sp3x0_yaa}), with $\alpha$ and $\beta$ given by Eqs. (\ref{anaa}) and (\ref{bnaa}).

To remove the secular function, we first implement a connection between the \textit{bare} amplitude $A_0$ and its \textit{dressed} version $A$. The connection reads%
\begin{equation}
A_{0}=A\left( 1-\varepsilon ^{2}\beta \mathcal{S}_{0}\left\vert A\right\vert
^{2}+\mathcal{O}\left( \varepsilon ^{3}\right) \right) \text{,}
\end{equation}%
from which we get%
\begin{equation}
\phi _{D}\left( \theta \right) =\varepsilon Ae^{i\theta }-\varepsilon ^{2}%
\frac{a_{3}}{3}A^{2}e^{2i\theta }+\varepsilon ^{2}a_{3}\left\vert
A\right\vert ^{2}+\varepsilon ^{3}\alpha A^{3}e^{3i\theta }+\varepsilon
^{3}\beta \left\vert A\right\vert ^{2}A\left( \mathcal{S}-\mathcal{S}%
_{0}\right) e^{i\theta }+\text{c.c.,}\label{dsky}
\end{equation}
i.e. the dressed version of Eq. (\ref{bs}). Here, $A$ and $\mathcal{S}_{0}$ are supposed to depend on both the renormalized scales $\theta_{0}$ and $\overline{\theta}_{0}$.

However, the dressed solution itself must be independent of $\theta_{0}$ and $\overline{\theta}_{0}$. It means that the derivatives of $\phi _{D}$ w.r.t. the renormalized scales must vanish. Then, in view of Eq. (\ref{dsky}), $\partial_{\theta_0} \phi _{D}=0$ and $\partial_{\overline{\theta }_{0}} \phi _{D}=0$ lead to%
\begin{equation}
\frac{\partial A}{\partial \theta _{0}}=\varepsilon ^{2}\beta \left\vert
A\right\vert ^{2}A\frac{\partial \mathcal{S}_{0}}{\partial \theta _{0}}+\mathcal{O}\left( \varepsilon ^{3}\right)\text{ \ \ and \ \ }\frac{\partial A}{\partial \overline{\theta }_{0}}=\varepsilon ^{2}\beta
\left\vert A\right\vert ^{2}A\frac{\partial \mathcal{S}_{0}}{\partial 
\overline{\theta }_{0}}+\mathcal{O}\left( \varepsilon ^{3}\right)\text{,}\label{rge1}
\end{equation}%
which must be satisfied from now on.

When taken simultaneously, the identities $\mathcal{S}=\mathcal{S}_{0}$, $\theta=\theta_{0}$ and $\overline{\theta}=\overline{\theta}_{0}$ define the so-called {\textit{minimal subtraction scheme}}. In this regime, the secular function is completely removed from $\phi _{D}(\theta)$, as we detail below.

To make Eqs. (\ref{rge1}) independent of $\mathcal{S}$, we first adopt the combination%
\begin{equation}
2i\frac{\partial A}{\partial \theta _{0}}+\frac{\partial ^{2}A}{\partial
\theta _{0}^{2}}-\frac{\partial ^{2}A}{\partial \overline{\theta }%
_{0}^{2}}=\varepsilon ^{2}\beta \left\vert A\right\vert ^{2} A \left( 2i\frac{%
\partial \mathcal{S}_{0}}{\partial \theta _{0}}+\frac{\partial ^{2}%
\mathcal{S}_{0}}{\partial \theta _{0}^{2}}-\frac{\partial ^{2}\mathcal{S}%
_{0}}{\partial \overline{\theta }_{0}^{2}}\right) \text{.}
\end{equation}%
Next, we assume the minimal subtraction regime. Then, one gets simply
\begin{equation}
2i\frac{\partial A}{\partial \theta }+\frac{\partial ^{2}A}{\partial
\theta ^{2}}-\frac{\partial ^{2}A}{\partial \overline{\theta }%
^{2}}=\varepsilon ^{2}\beta \left\vert A\right\vert ^{2} A\text{,}
\label{rgex_y1}
\end{equation}%
where we have used Eq. (\ref{fe_0x_y1}).

As a consequence of the minimal subtraction scheme, $\mathcal{S}$ is removed from the dressed solution. So, Eq. (\ref{dsky}) assumes the renormalized form%
\begin{equation}
\phi _{R}\left( \theta \right) =\varepsilon Ae^{i\theta }-\varepsilon ^{2}%
\frac{a_{3}}{3}A^{2}e^{2i\theta }+\varepsilon ^{2}a_{3}\left\vert
A\right\vert ^{2}+\varepsilon ^{3}\alpha A^{3}e^{3i\theta }+\text{c.c.,}\label{dsky1}
\end{equation}
which represents an analytical oscillon for a small-amplitude limit.

The connection between the oscillon above and a $Q$-ball field emerges from an additional step. In this sense, we introduce a complex field $\Psi$ as
\begin{equation}
\Psi \left( \theta \right) =\varepsilon \sqrt{\frac{\beta }{2}}%
Ae^{i\theta }\text{,}  \label{ncfx_y1}
\end{equation}%
from which the RG Eq. (\ref{rgex_y1}) assumes the form %
\begin{equation}
\left ( \frac{\partial ^{2}}{\partial t^{2}}-%
\frac{\partial ^{2}}{\partial x^{2}}   + 1 \right ) \Psi=2 \left\vert
\Psi \right\vert ^{2} \Psi\text{.}  \label{eom1}
\end{equation}

Equation (\ref{eom1}) indicates that the complex field behaves according to the Lagrange density
\begin{equation}
\mathcal{L}=\left\vert \partial _{\mu }\Psi \right\vert ^{2}- U ( \left \vert \Psi \right \vert )\text{,}\label{lqb}
\end{equation}%
where the upside-down wine-bottle potential
\begin{equation}
U ( \left \vert \Psi \right \vert ) = \left\vert \Psi
\right\vert ^{2} \left ( 1-\left\vert \Psi \right\vert ^{2} \right ) \text{}\label{lqb1}
\end{equation}%
allows $\Psi$ to assume a spatially localized periodic profile, i.e. a $Q$-ball solution.

In view of Eq. (\ref{ncfx_y1}), the renormalized oscillon (\ref{dsky1}) can be written as%
\begin{equation}
\phi _{R}\left( \theta \right) =\sqrt{\frac{2}{\beta }}\Psi -\frac{2a_{3}}{%
3\beta }\Psi ^{2}+\frac{2a_{3}}{\beta }\left\vert \Psi \right\vert
^{2}+\alpha \left( \frac{2}{\beta }\right) ^{\frac{3}{2}}\Psi ^{3}+\text{
c.c.,} \label{de1x1}
\end{equation}%
where $\Psi$ represents a $Q$-ball solution to be obtained from Eq. (\ref{eom1}).

The oscillon/$Q$-ball relation (\ref{de1x1}) is the main conclusion of this Section. That is, the analytical small-amplitude oscillon in a model \textit{with non-standard kinematics} is seeded by a $Q$-ball field inherent to an underlying theory.

Naturally, a non-trivial kinetic function $K(Y)$ changes the overall background drastically. So, it is quite surprising that the oscillon/$Q$-ball connection remains possible even in such a generalized scenario. Moreover, note that the complex field exhibits canonical dynamics. Therefore, both usual and generalized oscillons are seeded by the very same ingredient, i.e. standard $Q$-balls.


An additional aspect deserves attention. The complex field (\ref{ncfx_y1}) imposes $\beta > 0$. It means that the oscillon/$Q$-ball relation (\ref{de1x1}) only makes sense if%
\begin{equation}
 \frac{10a_{3}^{2}}{3}+3a_{4}+\frac{3f_{2}}{2}>0
\label{bnnaa}
\end{equation}%
is fulfilled, see Eq. (\ref{bnaa}).

Equation (\ref{bnnaa}) represents a bound to be imposed on the values of $f_2$. This bound is defined in terms of $a_{3}$ and $a_{4}$. So, it is determined by the specific potential. In summary, the potential restricts the strength of the novel effects. This conclusion arises naturally from $\beta > 0$, and its consequences will be explored in what follows.

Surprisingly, the oscillon/$Q$-ball relation holds even for $a_3=a_4=0$. In this case, its existence is supported exclusively by the generalized kinetic function (via $f_2>0$). Therefore, it is a direct consequence of non-trivial dynamics. We return to this novel possibility later below.


\subsection{Effective examples: one $Q$-ball solution} \label{subsecIIa}

Now, we explore two particular scenarios. They differ from each other by their potentials. The first case contains the $\phi ^{3}$-potential, while the second model is defined by the inverse $\phi ^{4}$-one.

Before we proceed, it is necessary to specify the $Q$-ball solution to be used to seed the analytical oscillon. For simplicity, we choose $\Omega =1$ and $Q=0$. Then, Eq. (\ref{eom1}) provides
\begin{equation}
\Psi \left( x,t \right)=\frac{\lambda e^{i\omega t}}{\cosh \left( \lambda x\right) }\text{.}
\label{cosh1}
\end{equation}%
It describes a stationary $Q$-ball with frequency $\omega =\sqrt{1-\lambda ^{2}}$. Here, $\lambda$ is a scale parameter. In what follows, the renormalized oscillon (\ref{de1x1}) is generated by the one $Q$-ball solution (\ref{cosh1}).

\subsubsection{The $\phi ^{3}$-potential} \label{subsecIIa1}

We illustrate our results by choosing%
\begin{equation}
V\left( \phi \right) =\frac{\phi ^{2}}{2}-\frac{\phi ^{3}}{3}\label{p3}\text{,}
\end{equation}%
which stands for the $\phi ^{3}$-potential. It was recently applied to explore the connection between oscillons and sphalerons, see Ref. \cite{prd36}.

The comparison between Eqs. (\ref{gg4}) and (\ref{p3}) reveals that $a_{3}=1$, while all other coefficients vanish. In this case, the renormalized formula (\ref{de1x1}) reduces to%
\begin{equation}
\phi _{R}\left( x,t  \right) =\sqrt{\frac{2}{\beta }}\Psi -\frac{2}{%
3\beta }\Psi ^{2}+\frac{2}{\beta }\left\vert \Psi \right\vert
^{2}+\alpha \left( \frac{2}{\beta }\right) ^{\frac{3}{2}}\Psi ^{3}+\text{
c.c.,} \label{de1x1xx}
\end{equation}%
with $\alpha$ and $\beta$ given by%
\begin{equation}
\alpha =\frac{1}{12}+\frac{3f_{2}}{16} \text{ \ \ and \ \ }\beta =\frac{10}{3}+\frac{3f_{2}}{2}%
\text{,}  \label{anaaxx}
\end{equation}
see Eqs. (\ref{anaa}) and (\ref{bnaa}), respectively.

As we have clarified, $\Psi$ in Eq. (\ref{de1x1xx}) should be replaced by the one $Q$-ball solution (\ref{cosh1}). Consequently, the analytical oscillon itself only exists for%
\begin{equation}
f_{2}>-\frac{20}{9}\text{,} \label{f2phi3}
\end{equation}
see Eq. (\ref{bnnaa}). 
In what follows, we restrict our analysis to $f_n > 0$, for which condition (\ref{f2phi3}) is automatically satisfied.


\begin{figure*}[!ht]
\begin{center}
  \centering
    \includegraphics[{angle=0,width=16cm,height=8cm}]{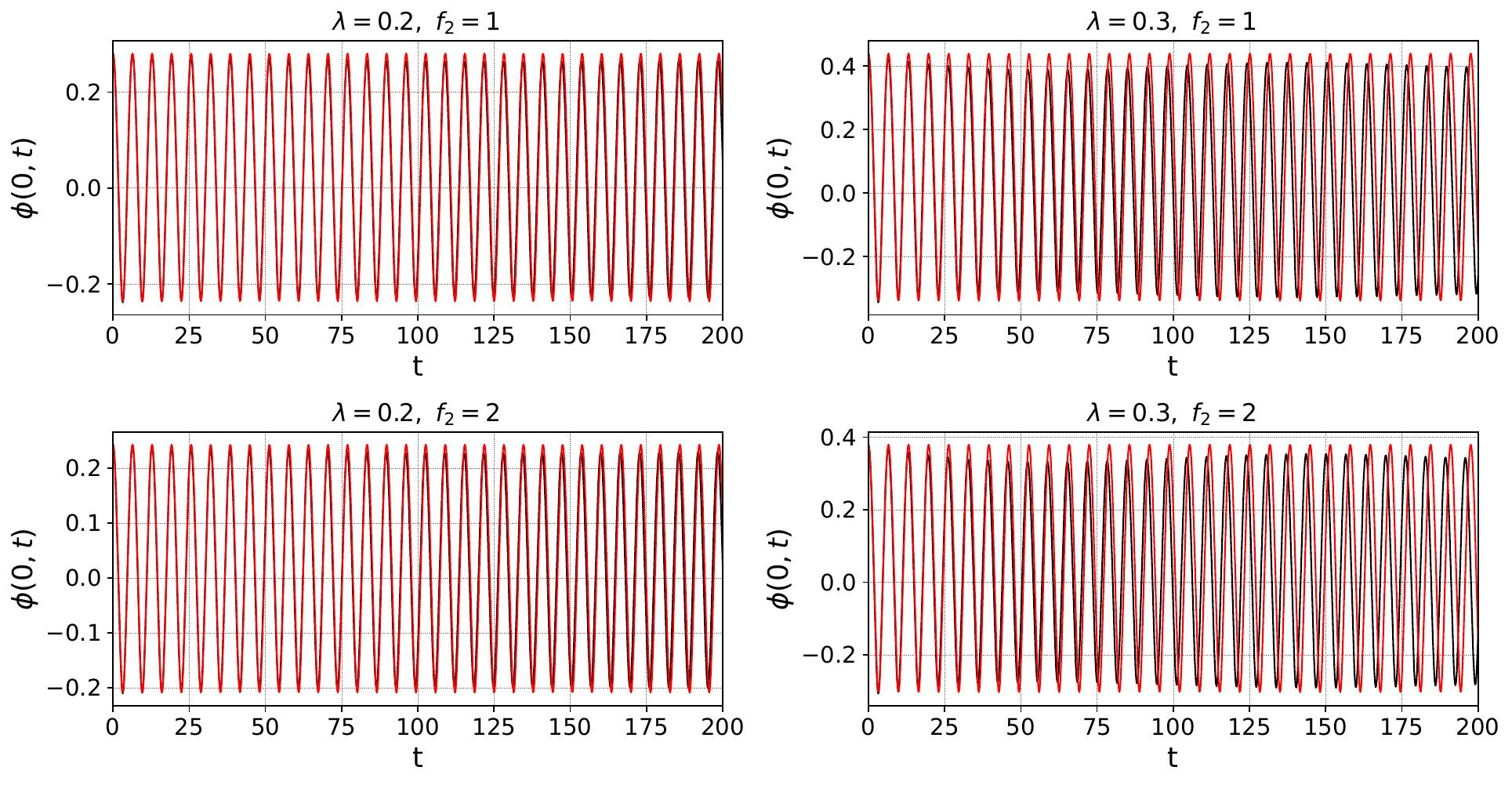}\label{phi3_01_01}
    \vspace{-0.5cm}
  \caption{Results for the $\phi^3$-potential Eq. (\ref{p3}). The numerical oscillon appears as the black line, while the renormalized (analytical) formula is represented by the red one. We have used $f_2=1$ (upper line) and $f_2=2$ (lower line), with $\lambda=0.2$ (left column) and $\lambda=0.3$ (right column).}
  \label{fig_1A}
\end{center}
\end{figure*}

To corroborate our results, we now verify whether the renormalized formula reproduces the evolution of a generalized oscillon. Effectively, we study Eq. (\ref{gceom0xxx}) (rewritten in terms of $t$ and $x$) in the presence of the potential (\ref{p3}), with the kinetic function $K \left ( Y \right ) = Y + \frac{f_2}{2} Y^2$. We implement Eq. (\ref{de1x1xx}) with $t=0$ as the initial state. Then, we solve the numerical problem for different values of $\lambda$ and $f_2$.

Figure \ref{fig_1A} presents the solution for the field at the center of mass. The numerical oscillon is shown as the black line. It is compared to the analytical formula (\ref{de1x1xx}) (red line). 

The comparison reveals that the renormalized oscillon reproduces the numerical behavior very precisely. For small initial amplitudes, the numerical solution does not develop relevant amplitude modulations. This allows for the mapping of the numerical profile using the analytical formula based exclusively on the one $Q$-ball solution (\ref{cosh1}).

On the other hand, an excited oscillon takes place as the initial amplitude gets higher. In this case, the description of the generalized numerical behavior via the renormalized oscillon based on a single $Q$-ball is no longer accurate. As time evolves, their differences become more and more pronounced.

The excited oscillon develops non-negligible amplitude modulations. This fact suggests that its reproduction may now include two different degrees of freedom. That is, a two $Q$-ball solution may be used to seed the renormalized formula. We return to this discussion later.

\subsubsection{The inverse $\phi ^{4}$-potential.} \label{subsecIIa2}

Now, we explore a second example. Its potential reads%
\begin{equation}
V\left( \phi \right) =\frac{\phi ^{2}}{2}-\frac{\phi ^{4}}{4}\label{pi4}\text{,}
\end{equation}%
i.e. the inverse version of the standard $\phi^4$-potential, see Ref. \cite{prd37}.

Comparison between Eqs.~(\ref{gg4}) and (\ref{pi4}) leads to $a_{3}=0$ and $a_{4}=1$. All additional coefficients vanish, and the analytical formula (\ref{de1x1}) reduces to%
\begin{equation}
\phi _{R}\left( x,t \right) =\sqrt{\frac{2}{\beta }}\Psi +\alpha \left( \frac{2}{\beta }\right) ^{\frac{3}{2}}\Psi ^{3}+\text{
c.c.,} \label{de1x1yy}
\end{equation}%
where $\alpha$ and $\beta$ now read%
\begin{equation}
\alpha =-\frac{1}{8}+\frac{3f_2}{16}\text{ \ \ and \ \ }\beta =3+\frac{3f_2}{2}\label{xxy}\text{,}
\end{equation}%
while $f_{2}$ is constrained to satisfy%
\begin{equation}
f_{2}>-2\text{,} \label{f2pi3}
\end{equation}
see Eqs. (\ref{anaa}), (\ref{bnaa}) and (\ref{bnnaa}), respectively.

The interpretation is the same as before, i.e. the single $Q$-ball solution (\ref{cosh1}) serves as the seed to the renormalized oscillon (\ref{de1x1yy}). Consequently, it holds only when Eq. (\ref{f2pi3}) is satisfied. However, note that we have chosen all $f_n$'s in Eq. (\ref{gg5}) positive. So, constraint (\ref{f2pi3}) is fulfilled automatically. 

We validate our results by verifying whether our analytical formula mimics the numerical behavior of the generalized oscillon. We consider the renormalized profile (\ref{de1x1yy}) with $t=0$ as the initial configuration. Then, we solve (\ref{gceom0xxx}) in the presence of (\ref{pi4}), with $K \left ( Y \right ) = Y + \frac{f_2}{2} Y^2$.

\begin{figure*}[!ht]
\begin{center}
  \centering
    \includegraphics[{angle=0,width=16cm,height=8cm}]{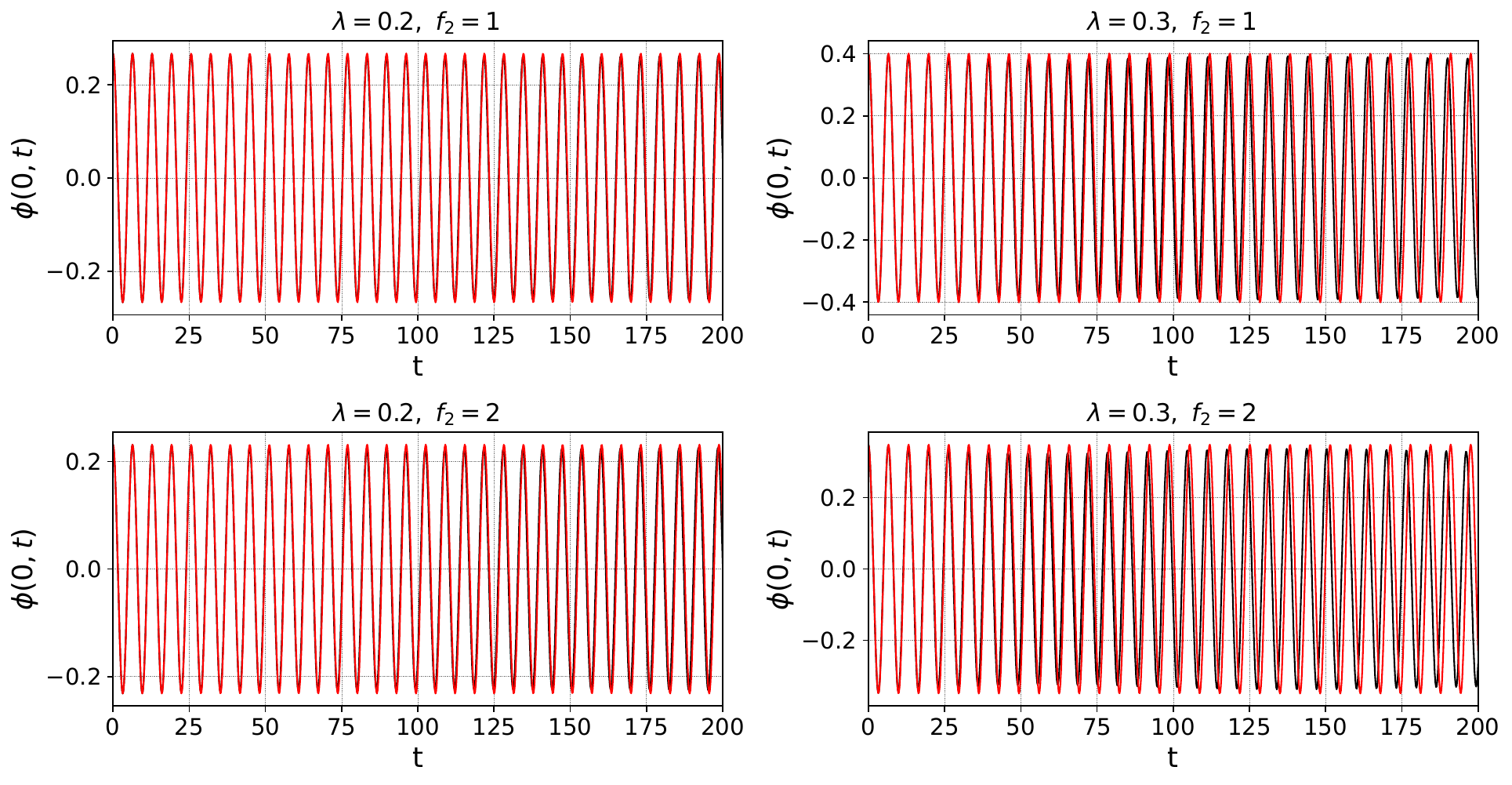}\label{phi4inv_01_01}
    \vspace{-0.5cm}
  \caption{Results for the inverse $\phi^4$-potential Eq. (\ref{pi4}). The numerical oscillon appears as the black line, while the renormalized (analytical) formula is represented by the red one. We have used $f_2 = 1$
(upper line) and $f_2 = 2$ (lower line), with $\lambda = 0.2$ (left column) and $\lambda = 0.3$ (right column).}
  \label{fig_2A}
\end{center}
\end{figure*}

The comparison between numerical and analytical solutions appears in Fig. \ref{fig_2A} for different $\lambda$ and $f_2$. For small initial amplitudes, we again observe a very good agreement. As the small-amplitude regime is annihilated, pronounced modulations take place, and the correspondence with the analytical formula loses accuracy.

Note that Eq. (\ref{eom1}) lies on the basis of both examples discussed here. As a consequence, their renormalized oscillons are seeded by the same $Q$-ball solution (\ref{cosh1}). This fact means that these two models belong to the same \textit{universality class}.

It is important to point out that our generalized scenario also admits a different universality class whose analytical formula will be derived later. Now, we focus on the implementation of a two $Q$-ball solution in order to reproduce the modulated profile inherent to an excited oscillon.

\subsection{Amplitude modulations: two $Q$-balls solution} \label{subsecIII}

As the small-amplitude regime is lost, excited oscillons develop relevant amplitude modulations whose description requires two degrees of freedom (DoF). So, adequate reproduction of those profiles cannot be achieved via an analytical formula based on the one $Q$-ball solution.

It is then necessary to seed the renormalized profile with a {\textit{two}} $Q$-balls solution. In this case, each $Q$-ball contributes with its own DoF to the description of the excited oscillon, including its modulated behavior.

We now introduce such a solution. First, we point out that the model (\ref{lqb}) can be approximated by
\begin{equation}
\mathcal{L}_{\mathbb{C}\text{sG}}=\frac{ \left\vert \partial _{\mu }\Psi \right\vert ^{2}- U \left ( \left\vert
\Psi \right\vert \right )}{1-\left\vert
\Psi \right\vert ^{2}} \text{,}\label{lcsg}
\end{equation}
which differs from that model by a factor of $1+\mathcal{O}\left( \left\vert
\Psi \right\vert ^{2} \right)$. The corresponding EoM reads%
\begin{equation}
\partial _{\mu }\partial ^{\mu }\Psi+\Psi = \left\vert
\Psi \right\vert ^{2}\Psi-\overline{\Psi}\frac{\partial_{\mu}\Psi\partial^{\mu}\Psi}{1-\left\vert
\Psi \right\vert ^{2}}\text{,}  \label{csg}
\end{equation}
which can then be taken as an approximation of Eq. (\ref{eom1}).

Lagrange density (\ref{lcsg}) defines the complex sine-Gordon model. It is known to support exact multisoliton solutions, see Ref. \cite{prd38}. In particular, we consider a bound state formed by two coincident $Q$-balls that are superposed at the origin. Then, the corresponding solution reads
\begin{equation}
\Psi \left( x,t\right) =\frac{i\left( \omega _{1}-\omega _{2}\right)
\left( \frac{\lambda _{1}e^{i \omega _{1} t}}{\cosh
\left( \lambda _{1}  x\right) }-\frac{\lambda _{2}e^{i%
\omega _{2} t}}{\cosh \left( \lambda _{2} x\right) }\right) }{1-\omega _{1}\omega _{2}-\lambda _{1}\lambda
_{2}\left( \tanh \left( \lambda _{1} x\right) \tanh
\left( \lambda _{2} x\right) +\frac{\cos \left( \left ( \omega _{1}-\omega _{2} \right ) t\right) }{\cosh \left( \lambda _{1} x\right) \cosh \left( \lambda _{2} x\right) }\right) }\label{tqbs}\text{,}
\end{equation}
which satisfies Eq. (\ref{csg}). For simplicity, the total momentum was assumed to vanish. The frequencies of the $Q$-balls are $\omega _{1}=\sqrt{1-\lambda _{1}^{2}}$ and $\omega_{2}=\sqrt{1-\lambda _{2}^{2}}$, while $\lambda _{1}$ and $\lambda _{2}$ represent scale parameters, as before.

We revisit the two effective scenarios studied previously, i.e. the $\phi^3$- and inverse $\phi^4$- potentials. The renormalized formula is now seeded by the two $Q$-balls solution (\ref{tqbs}). As we demonstrate, this approach captures general aspects of the modulated behavior inherent to an excited generalized oscillon.

\subsubsection{The $\phi ^{3}$-potential vs. the inverse $\phi^4$-one}

As we have clarified previously, the generalized $\phi^3$-model (\ref{p3}) gives rise to the renormalized oscillon (\ref{de1x1xx}), with $\alpha$ and $\beta$ defined by Eqs. (\ref{anaaxx}), and $f_{2}>-20/9$, see Eq. (\ref{f2phi3}). In that opportunity, we have used the single $Q$-ball solution (\ref{cosh1}) to seed the analytical formula. Instead of that, we now replace $\Psi$ in Eq. (\ref{de1x1xx}) by the two $Q$-balls profile (\ref{tqbs}).

The resulting expression at $t=0$ is assumed as the initial configuration, from which we again solve the non-canonical case $K \left ( Y \right ) = Y+\frac{f_2}{2} Y^2$ numerically. The results appear in Figs. \ref{fig_1B} and \ref{fig_2Ba} below.

\begin{figure*}[!ht]
\begin{center}
  \centering
    \includegraphics[{angle=0,width=16cm,height=8cm}]{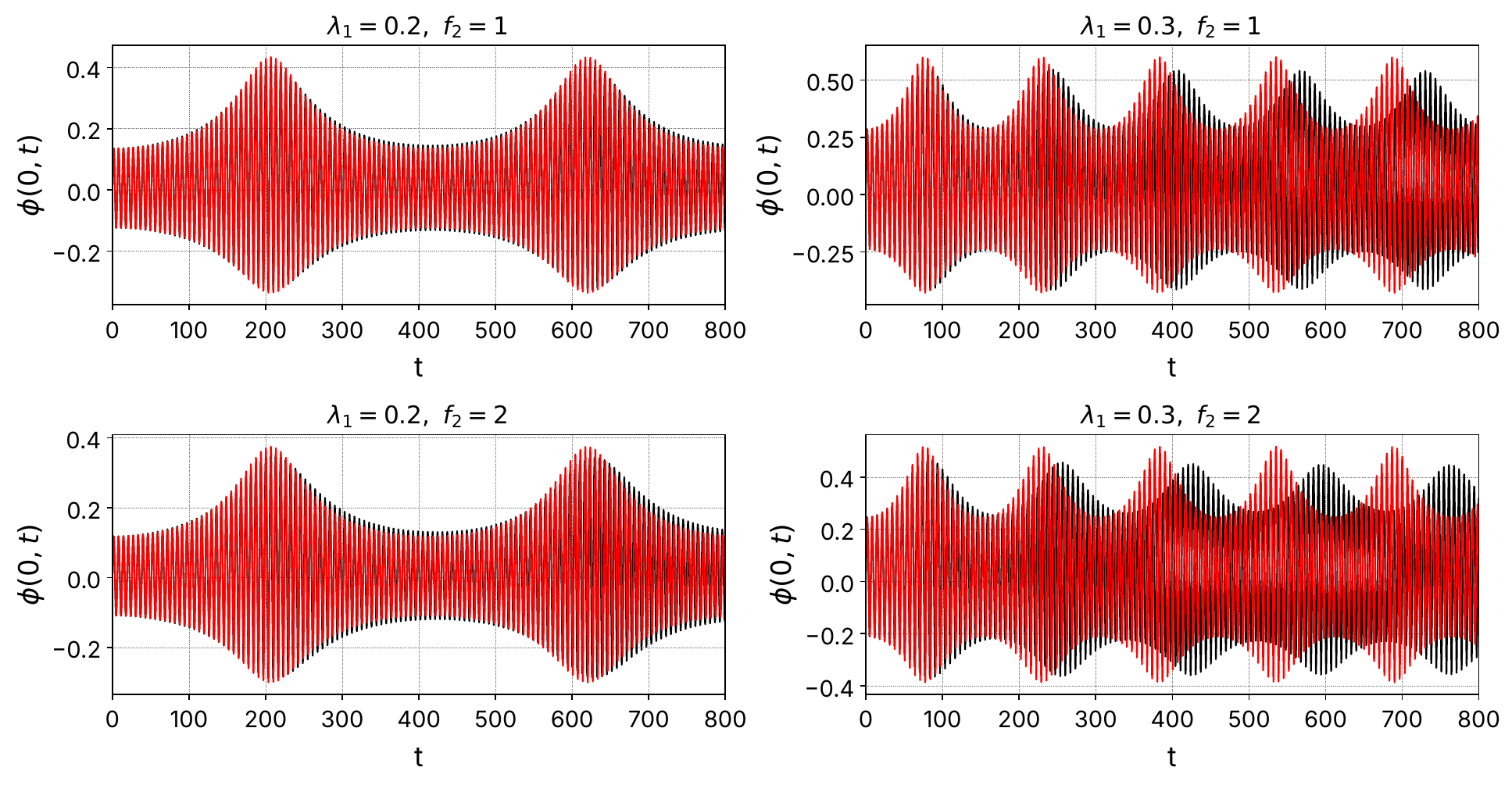}\label{phi3_01_01_005}
    \vspace{-0.5cm}
  \caption{Results for the $\phi^3$-potential Eq. (\ref{p3}). The numerical oscillon appears as the black line, while the renormalized (analytical) formula is represented by the red one. We have used $f_2=1$ (upper line) and $f_2=2$ (lower line), with $\lambda_1=0.2$ (left column) and $\lambda_1=0.3$ (right column). Here, $\lambda_2=-0.1$ is fixed.}
  \label{fig_1B}
\end{center}
\end{figure*}

Figure \ref{fig_1B} presents the field at the center of mass for different $\lambda_1$ and $f_2$, with $\lambda_2$ fixed. The numerical profile is mimicked by the renormalized one with great accuracy. For small and moderate initial amplitudes, the agreement is even better. Some concordance also occurs for large amplitudes. These results indicate that modulated behavior emerges from the interaction between two unmodulated oscillons.

This conclusion is corroborated by the results in Fig. \ref{fig_2Ba}. It shows $\phi(x=0,t)$, but now for various $\lambda_2$ and $f_2$. In this case, $\lambda_1$ is fixed. The modulated oscillon is again mapped by the analytical formula very precisely. Such a precision is especially better in the limit of small modulations. Nevertheless, in the large modulation regime, some accuracy still remains.

We also discuss the results for the inverse $\phi^4$-potential (\ref{pi4}). Now, the analytical formula is given by Eq. (\ref{de1x1yy}), $\alpha$ and $\beta$ read as in (\ref{xxy}), with $f_{2}>-2$, see Eq. (\ref{f2pi3}). We again use the two $Q$-balls solution (\ref{tqbs}) to generate renormalized profile itself.

\begin{figure*}[!ht]
\begin{center}
  \centering
    \includegraphics[{angle=0,width=16cm,height=8cm}]{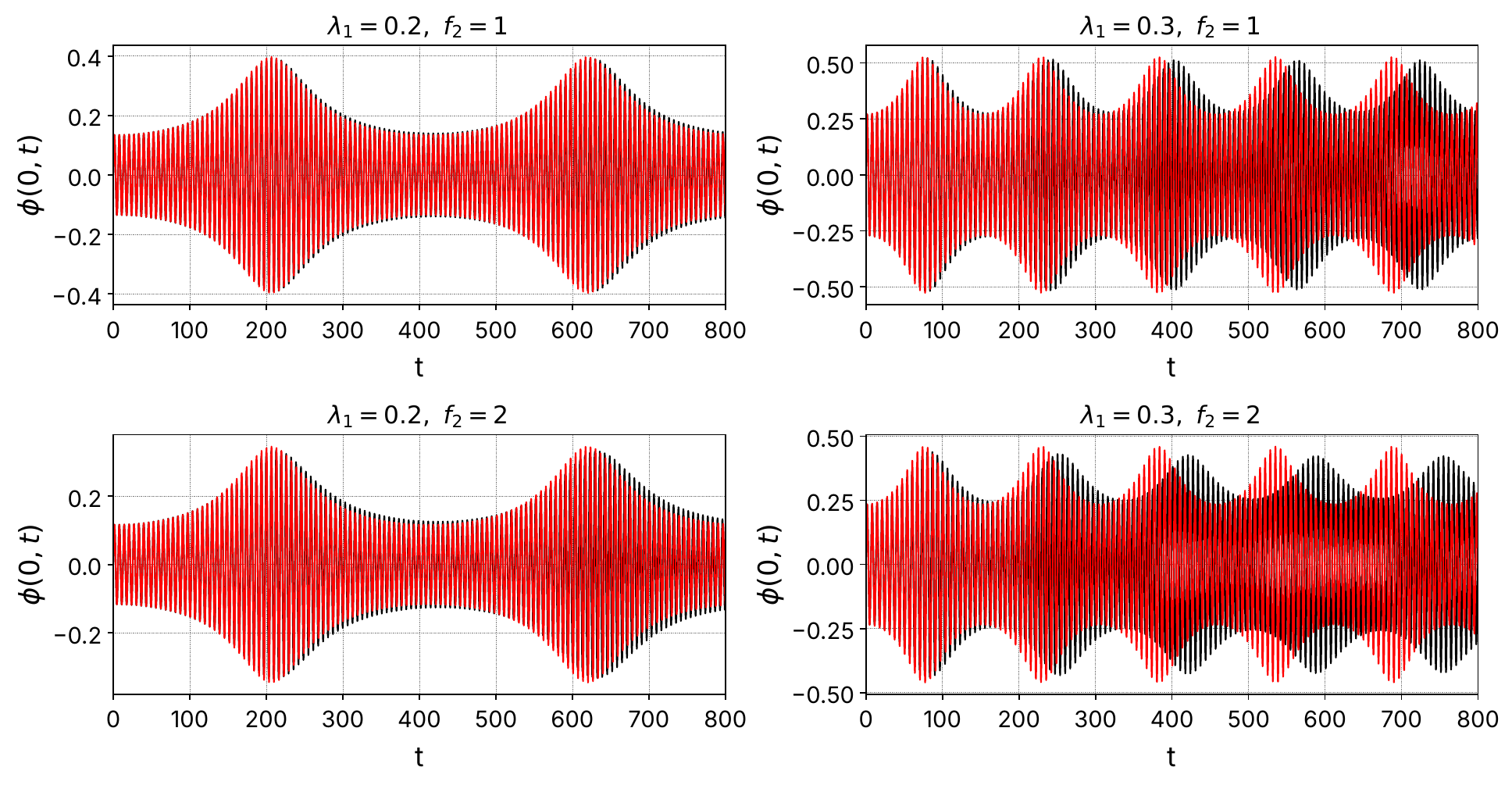}\label{phi4inv_01_01_005}
    \vspace{-0.5cm}
  \caption{Results for the inverse $\phi^4$-potential Eq. (\ref{pi4}). The numerical oscillon appears as the black line, while the renormalized (analytical) formula is represented by the red one. We have used $f_2=1$ (upper line) and $f_2=2$ (lower line), with $\lambda_1=0.2$ (left column) and $\lambda_1=0.3$ (right column). Here, $\lambda_2=-0.1$ is fixed.}
  \label{fig_3B}
\end{center}
\end{figure*}
\begin{figure*}[!ht]
\begin{center}
 \centering
   \includegraphics[{angle=0,width=16cm,height=8cm}]{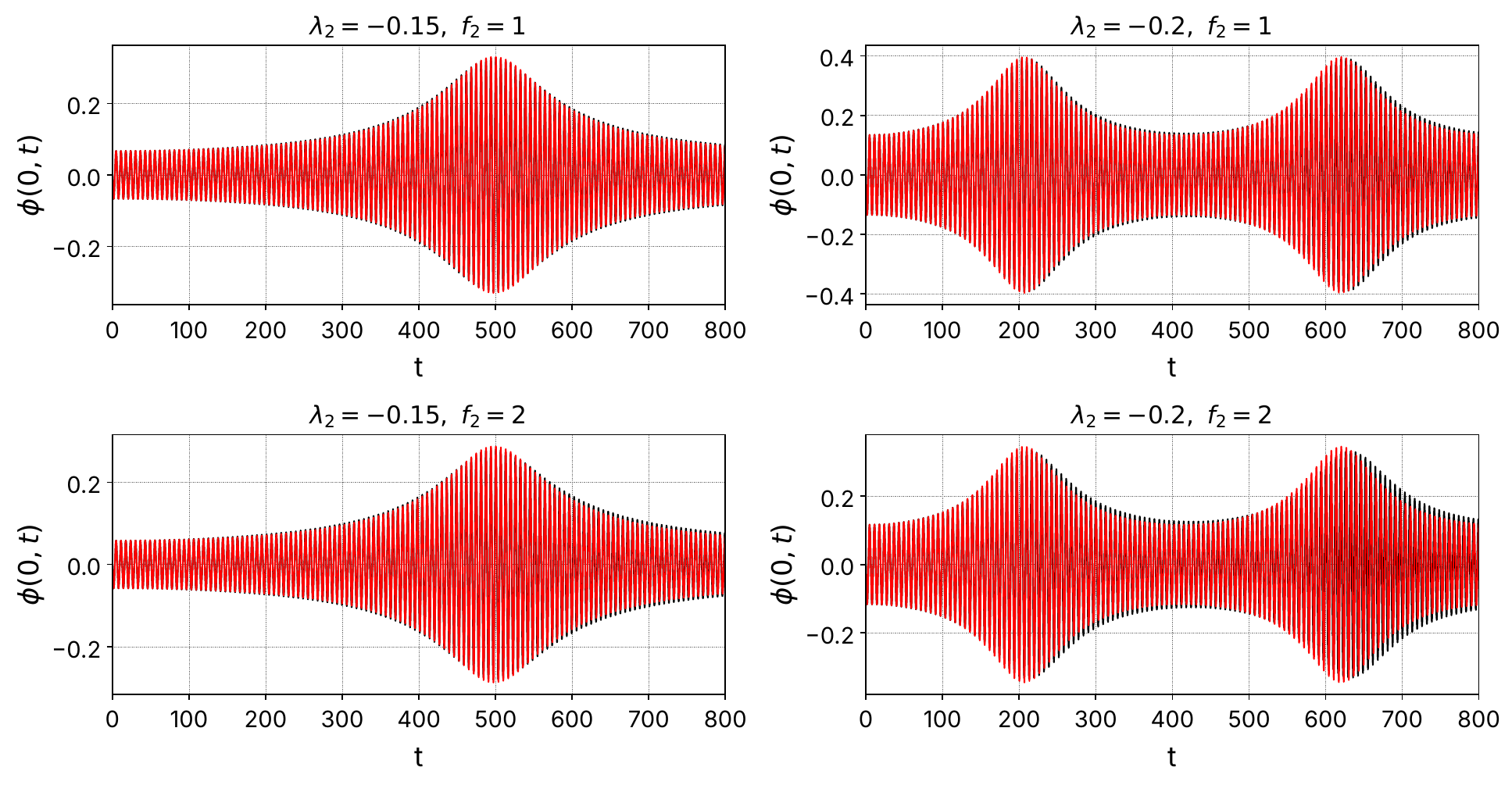}\label{phi4inv_01_015_008}
    \vspace{-0.5cm}
  \caption{Results for the inverse $\phi^4$-potential Eq. (\ref{pi4}). The numerical oscillon appears as the black line, while the renormalized (analytical) formula is represented by the red one. We have used $f_2=1$ (upper line) and $f_2=2$ (lower line), with $\lambda_2=-0.15$ (left column) and $\lambda_2=-0.2$ (right column). Here, $\lambda_1=0.1$ is fixed.}
  \label{fig_2B}
\end{center}
\end{figure*}

Figures \ref{fig_3B} and \ref{fig_2B} show the field at the center of mass for different $\lambda_1$, $\lambda_2$ and $f_2$. These results reinforce the conclusion attained before, i.e. the analytical formula based on the two $Q$-balls profile can be applied to map the numerical behavior of an excited non-canonical oscillon.

\begin{figure*}[!ht]
\begin{center}
 \centering
   \includegraphics[{angle=0,width=16cm,height=8cm}]{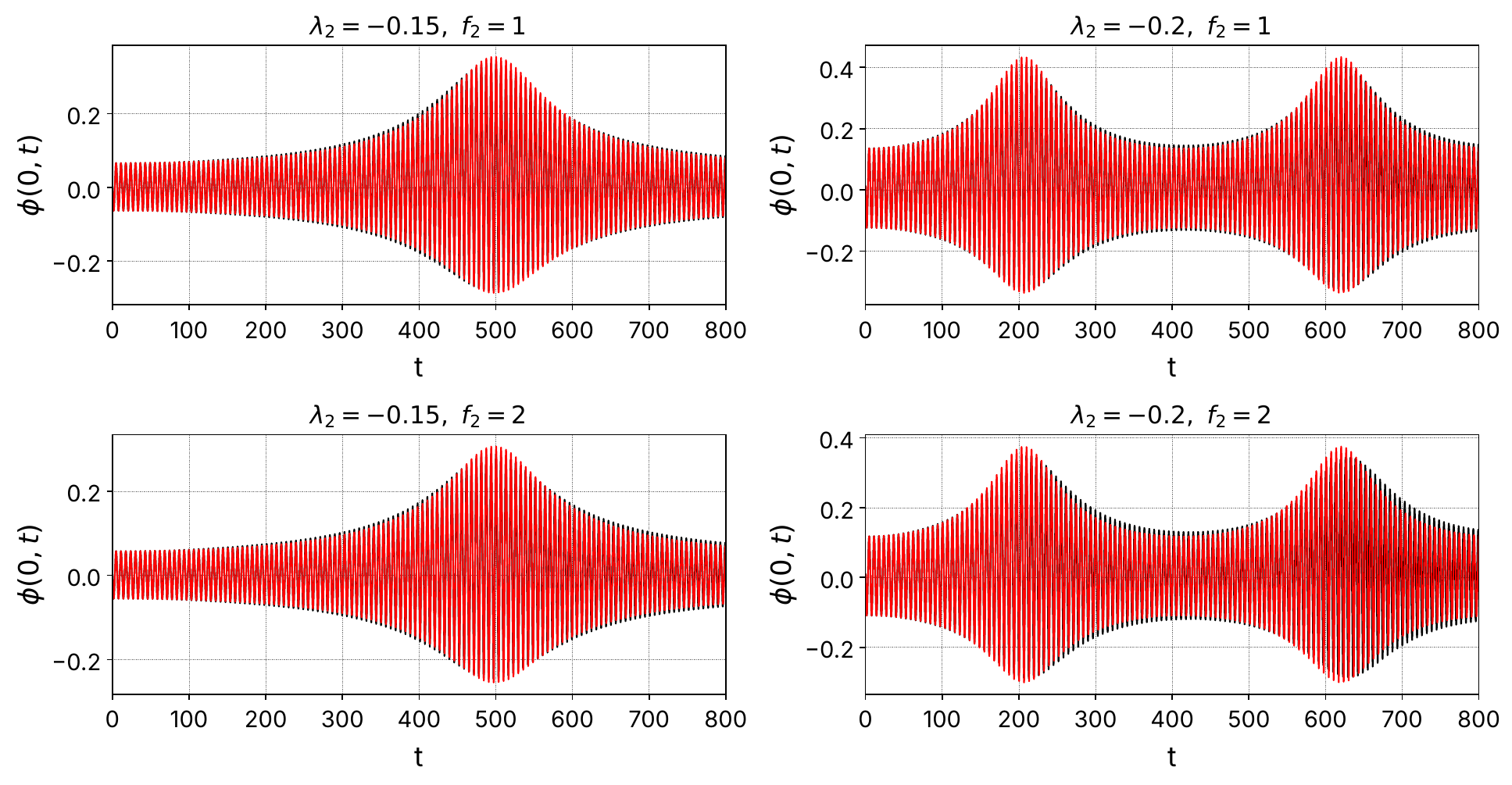}\label{phi3_01_015_008}
    \vspace{-0.5cm}
  \caption{Results for the $\phi^3$-potential Eq. (\ref{p3}). The numerical oscillon appears as the black line, while the renormalized (analytical) formula is represented by the red one. We have used $f_2=1$ (upper line) and $f_2=2$ (lower line), with $\lambda_2=-0.15$ (left column) and $\lambda_2=-0.2$ (right column). Here, $\lambda_1=0.1$ is fixed.}
  \label{fig_2Ba}
\end{center}
\end{figure*}

These two cases also reveal that the interaction of two $Q$-balls captures intricate amplitude modulations. In other words, nonlinear superposition of two unmodulated states produces generalized modulated configurations.

\section{Additional developments} \label{secIIb}

\subsection{Same universality class: the $\phi^2$-potential} \label{secIIb}

As we have discussed, the condition $\beta>0$ supports the oscillon/$Q$-ball relation, see Eq. (\ref{bnnaa}). In the case of standard kinematics, it is satisfied when at least one of $a_3$ and $a_4$ does not vanish. Nevertheless, our non-canonical model allows $\beta>0$ to be reached even for $a_3=a_4=0$.

When these coefficients vanish simultaneously, Eq. (\ref{bnnaa}) is still satisfied by any $f_2>0$. We immediately conclude that non-trivial kinematics itself supports not only the existence of analytical small amplitude oscillons, but also their description in terms of a $Q$-ball field. This effect is novel and finds no correspondence in the standard scenario.

We explore a concrete example. It is defined by%
\begin{equation}
V\left( \phi \right) =\frac{\phi ^{2}}{2}
\label{ep6}\text{,}
\end{equation}%
i.e. the simplest quadratic potential.

All $a_i$'s in Eq. (\ref{gg4}) vanish, and then one gets the analytical formula%
\begin{equation}
\phi _{R}\left( x,t \right) ={\frac{2\Psi}{\sqrt{3f_{2}}}} +\frac{\Psi ^{3}}{2\sqrt{3f_{2}}}+\text{
c.c.,} \label{de1x1n}
\end{equation}%
where $\alpha =3f_{2}/16$ and $\beta =3f_{2}/2$.

First, we use the one $Q$-ball solution (\ref{cosh1}) to seed the renormalized formula (\ref{de1x1n}). We adopt the resulting expression as the initial state, and plot the numerical evolution of a generalized oscillon.

\begin{figure*}[!ht]
\begin{center}
  \centering
    \includegraphics[{angle=0,width=16cm,height=8cm}]{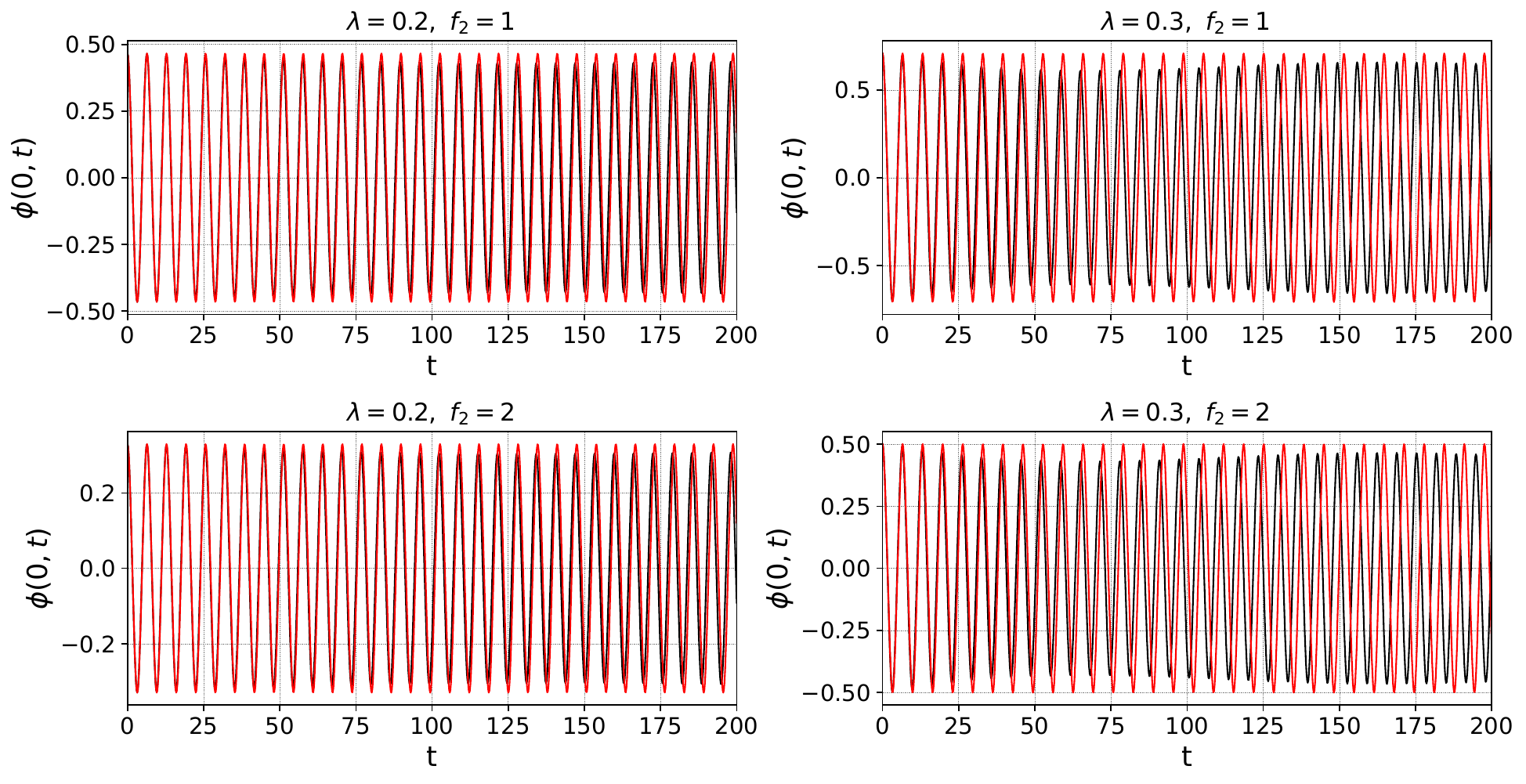}\label{phi6_01_01}
    \vspace{-0.5cm}
  \caption{Results for the $\phi^2$-potential Eq. (\ref{ep6}). The numerical oscillon appears as the black line, while the renormalized (analytical) formula is represented by the red one. We have used $f_2=1$ (upper line) and $f_2=2$ (lower line), with $\lambda=0.2$ (left column) and $\lambda=0.3$ (right column).}
  \label{fig_phi6A}
\end{center}
\end{figure*}

Figure \ref{fig_phi6A} shows the corresponding results. They corroborate the occurrence of well-defined oscillations for $a_3=a_4=0$. In the small-amplitude limit, the comparison between analytical and numerical solutions is more precise. In contrast, it loses accuracy as the initial amplitude increases.

\begin{figure*}[!ht]
\begin{center}
  \centering
    \includegraphics[{angle=0,width=16cm,height=8cm}]{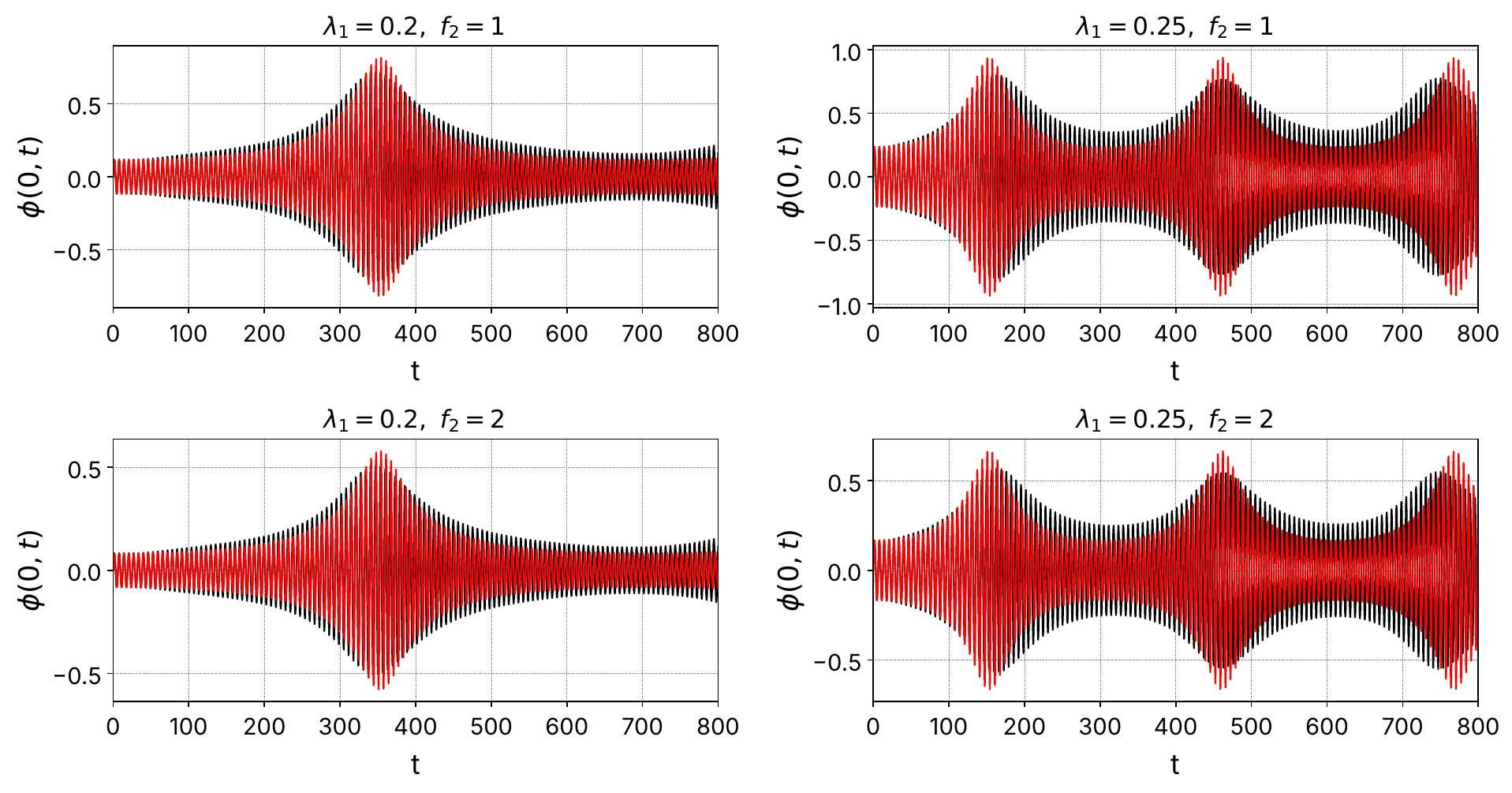}\label{phi6_01_01_005}
    \vspace{-0.5cm}
  \caption{Results for the $\phi^2$-potential Eq. (\ref{ep6}).  The numerical oscillon appears as the black line, while the renormalized (analytical) formula is represented by the red one. We have used $f_2=1$ (upper line) and $f_2=2$ (lower line), with $\lambda_1=0.2$ (left column) and $\lambda_1=0.25$ (right column). Here, $\lambda_2=-0.15$ is fixed.}
  \label{fig_phi6Ba}
\end{center}
\end{figure*}

\begin{figure*}[!ht]
\begin{center}
  \centering
    \includegraphics[{angle=0,width=16cm,height=8cm}]{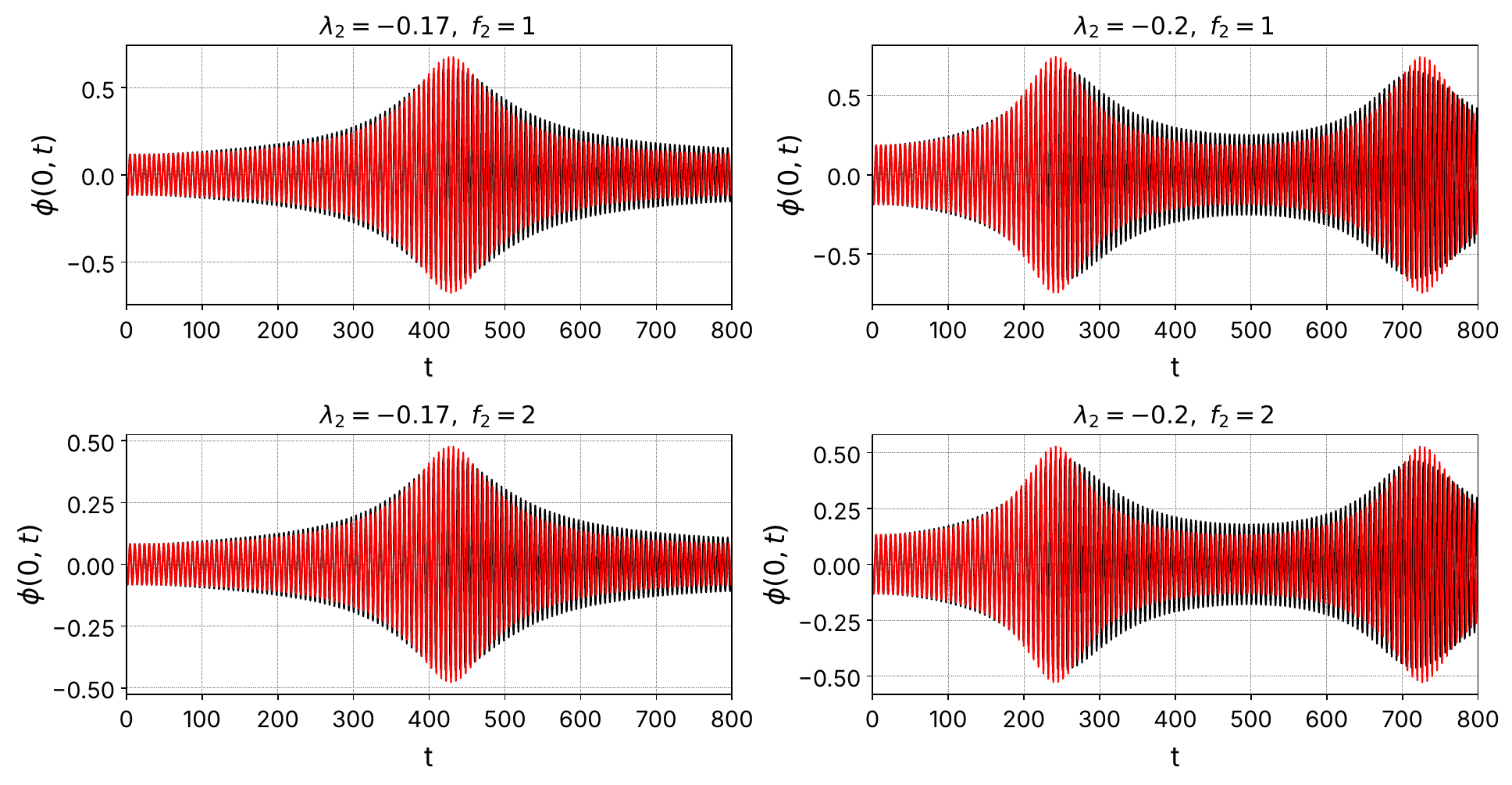}\label{phi6_05_015_008}
    \vspace{-0.5cm}
  \caption{Results for the $\phi^2$-potential Eq. (\ref{ep6}). The numerical oscillon appears as the black line, while the renormalized (analytical) formula is represented by the red one. We have used $f_2=1$ (upper line) and $f_2=2$ (lower line), with $\lambda_2=-0.17$ (left column) and $\lambda_2=-0.2$ (right column). Here, $\lambda_1=0.12$ is fixed.}
  \label{fig_phi6C}
\end{center}
\end{figure*}

As amplitude modulations appear, we replace $\Psi$ in Eq. (\ref{de1x1n}) by the two $Q$-ball profile (\ref{tqbs}). The comparison appears in Figs. \ref{fig_phi6Ba} and \ref{fig_phi6C}. We highlight that this approach is only possible because the non-standard $\phi^2$-oscillon belongs to the same universality class. That is, it depends directly on the RG Eq. (\ref{eom1}).

We conclude that generalized kinematics not only supports the existence of oscillons in connection to the $\phi^2$-model, but it also allows for their approximation via the oscillon/$Q$-ball relation.

\subsection{Different universality class: the exotic $\phi^6$-potential} \label{secIIb}

We end our work by discussing the case $\beta=0$. According to Eq. (\ref{ncfx_y1}), it leads to $\Psi=0$, from which the third order RGPE provides a non-physical result. So, in what follows, we go further and implement a higher order approximation.

To simulate $\beta=0$, we choose $a_3=a_4=0$ and $f_2=0$, see Eq. (\ref{bnaa}). As a consequence, Eqs. (\ref{gg4}) and (\ref{gg5}) reduce to%
\begin{equation}
V\left( \phi \right) = \frac{1}{2}\phi ^{2}
-\frac{a_5}{5}\phi^5-\frac{a_6}{6}\phi^6 \text{ \ \ and \ \ }K\left( Y\right) =Y+\frac{f_3}{3}Y^3\text{,}\label{gg4n}
\end{equation}%
respectively.

In addition, we approximate the oscillon field as
\begin{equation}
\phi = \varepsilon \phi _{1}+\varepsilon ^{4}\phi _{4}+\varepsilon ^{5}\phi _{5}\text{.}\label{neweq3}
\end{equation}%
For simplicity, we have implemented $\phi _{2}=\phi _{3}=0$, see Eq. (\ref{epx1}). We justify such a choice later.

Then, up to the {\textit{fifth}} order, Eq. (\ref{gceom0xxx}) decomposes into%
\begin{equation}
\frac{d^{2}\phi _{1}}{d\theta ^{2}}+\phi _{1}=0\text{,}  \label{ep1x_00aaa}
\end{equation}%
\begin{equation}
\frac{d^{2}\phi _{4}}{d\theta ^{2}}+\phi _{4}=a_{5}\phi _{1}^{4}\text{,}
\label{ep4x_00aaa}
\end{equation}%
\begin{equation}
\frac{d^{2}\phi _{5}}{d\theta ^{2}}+\phi _{5}+\frac{5f_{3}}{4}\left( \frac{%
d\phi _{1}}{d\theta }\right) ^{4}\frac{d^{2}\phi _{1}}{d\theta ^{2}}%
=a_{6}\phi _{1}^{5}\text{,}  \label{ep5x_00aaa}
\end{equation}
whose solutions are%
\begin{equation}
\phi _{1}\left( \theta \right) =A_{0}e^{i\theta }+\text{c.c.,}
\end{equation}%
\begin{equation}
\phi _{4}\left( \theta \right) =-\frac{a_{5}}{15}A_{0}^{4}e^{4i\theta }-\frac{4a_{5}}{3}\left\vert
A_{0}\right\vert ^{2}A_{0}^{2}e^{2i\theta }+3a_{5}\left\vert
A_{0}\right\vert ^{4}+\text{c.c.,}
\end{equation}%
\begin{equation}
\phi _{5}\left( \theta \right) =-\frac{1}{24}\left( a_{6}+\frac{5f_{3}}{4}\right) A_{0}^{5}e^{5i\theta }-%
\frac{5}{8}\left( a_{6}-\frac{3f_{3}}{4}\right) \left\vert A_{0}\right\vert
^{2}A_{0}^{3}e^{3i\theta }+10\left( a_{6}+\frac{f_{3}}{4}\right) \left\vert
A_{0}\right\vert ^{4}A_{0}e^{i\theta }\mathcal{S}+\text{c.c.,}
\end{equation}%
where we have again assumed that all integration constants vanish. We clarify that, whether $\phi _{2}$ and $\phi _{3}$ are taken into account in Eq. (\ref{neweq3}), one gets that they individually satisfy the same Eq. (\ref{ep1x_00aaa}). So, $\phi _{2}=\phi _{3}=0$ is a legitimate solution, as we have previously used.

The bare solution assumes the form%
\begin{eqnarray}
\phi _{B}\left( \theta \right) &=&\varepsilon A_{0}e^{i\theta }-\frac{\varepsilon
^{4}a_{5}}{15}A_{0}^{4}e^{4i\theta }-\frac{4\varepsilon ^{4}a_{5}}{3}%
\left\vert A_{0}\right\vert ^{2}A_{0}^{2}e^{2i\theta }+3\varepsilon
^{4}a_{5}\left\vert A_{0}\right\vert ^{4}-\frac{\varepsilon ^{5}}{24}%
\left( a_{6}+\frac{5f_{3}}{4}\right) A_{0}^{5}e^{5i\theta }  \notag \\
&&-\frac{5\varepsilon ^{5}}{8}\left( a_{6}-\frac{3f_{3}}{4}\right)
\left\vert A_{0}\right\vert ^{2}A_{0}^{3}e^{3i\theta }+10\varepsilon
^{5}\left( a_{6}+\frac{f_{3}}{4}\right) \left\vert A_{0}\right\vert
^{4}A_{0}e^{i\theta }\mathcal{S}+\text{c.c.,} \label{foa}
\end{eqnarray}
where $\mathcal{S}\left ( \theta,\overline{\theta } \right )$ again satisfies Eq. (\ref{fe_0x_y1}).

To remove the secular function, we propose the connection%
\begin{equation}
A_{0}=A\left( 1-10\varepsilon ^{4}\left( a_{6}+%
\frac{f_{3}}{4}\right) \left\vert A\right\vert ^{4} \mathcal{S}_{0}+\mathcal{O}\left( \varepsilon
^{5}\right) \right) \text{,}
\end{equation}%
via which one gets the dressed solution%
\begin{eqnarray}
\phi _{D}\left( \theta \right) &=&\varepsilon Ae^{i\theta }-%
\frac{\varepsilon ^{4}a_{5}}{15}A^{4}e^{4i\theta }-\frac{4\varepsilon ^{4}a_{5}}{3}%
\left\vert A\right\vert ^{2}A^{2}e^{2i\theta }+3\varepsilon
^{4}a_{5}\left\vert A\right\vert ^{4}-\frac{\varepsilon ^{5}}{24}\left(
a_{6}+\frac{5f_{3}}{4}\right) A^{5}e^{5i\theta }  \notag \\
&&-\frac{5\varepsilon ^{5}}{8}\left( a_{6}-\frac{3f_{3}}{4}\right)
\left\vert A\right\vert ^{2}A^{3}e^{3i\theta }+10\varepsilon ^{5}\left(
a_{6}+\frac{f_{3}}{4}\right) \left\vert A\right\vert ^{4}Ae^{i\theta }\left( 
\mathcal{S}-\mathcal{S}_{0}\right) +\text{c.c.,} \label{fo5oap}
\end{eqnarray}
while $\partial_{\theta_0} \phi _{D}=0$ and $\partial_{\overline{\theta }_{0}} \phi _{D}=0$ provide%
\begin{equation}
\frac{\partial A}{\partial \theta _{0}}=10\varepsilon ^{4}\left( a_{6}+\frac{%
f_{3}}{4}\right) \left\vert A\right\vert ^{4}A\frac{\partial \mathcal{S}_{0}%
}{\partial \theta _{0}}+\mathcal{O}\left( \varepsilon ^{5}\right)\text{ \ \ and \ \ }\frac{\partial A}{\partial \overline{\theta }_{0}}=10\varepsilon ^{4}\left(
a_{6}+\frac{f_{3}}{4}\right) \left\vert A\right\vert ^{4}A\frac{\partial 
\mathcal{S}_{0}}{\partial \overline{\theta }_{0}}+\mathcal{O}\left( \varepsilon ^{5}\right)\text{,}\label{rge2}
\end{equation}%
where $A=A \left (\theta_{0},\overline{\theta}_{0} \right )$ and $\mathcal{S}_{0}=\mathcal{S}_{0}  \left (\theta_{0},\overline{\theta}_{0} \right )$.

Despite the apparent similarity between Eqs. (\ref{rge2}) and (\ref{rge1}), their differences play an important role. In what follows, we demonstrate how they lead to an analytical oscillon that belongs to a novel universality class.

We adopt the minimal subtraction regime. Moreover, we choose%
\begin{equation}
2i\frac{\partial A}{\partial \theta _{0}}+\frac{\partial ^{2}A}{\partial
\theta _{0}^{2}}-\frac{\partial ^{2}A}{\partial \overline{\theta }_{0}^{2}}%
=10\varepsilon ^{4}\left( a_{6}+\frac{f_{3}}{4}\right) \left( 2i\frac{\partial \mathcal{S}_{0}}{\partial \theta
_{0}}+\frac{\partial ^{2}\mathcal{S}_{0}}{\partial \theta _{0}^{2}}-\frac{%
\partial ^{2}\mathcal{S}_{0}}{\partial \overline{\theta }_{0}^{2}}\right)\left\vert
A\right\vert ^{4}A 
\text{,}
\end{equation}%
whose reduced version reads%
\begin{equation}
2i\frac{\partial A}{\partial \theta }+\frac{\partial ^{2}A}{\partial
\theta^{2}}-\frac{\partial ^{2}A}{\partial \overline{\theta }^{2}}%
=10\varepsilon ^{4}\left( a_{6}+\frac{f_{3}}{4}\right) \left\vert
A\right\vert ^{4}A\text{,}  \label{rgex_yaaa}
\end{equation}%
where we have used Eq. (\ref{fe_0x_y1}).

We define the complex field $\Psi$ as%
\begin{equation}
\Psi \left( \theta \right) =\frac{\varepsilon }{\gamma }Ae^{i\theta
}\text{,}  \label{ncfx_ya}
\end{equation}%
from which Eq. (\ref{rgex_yaaa}) assumes the form%
\begin{equation}
\frac{\partial ^{2}\Psi }{\partial t^{2}}-%
\frac{\partial ^{2}\Psi }{\partial x^{2}}+\Psi =3\left\vert \Psi \right\vert
^{4}\Psi \text{.}  \label{eoma}
\end{equation}%
Here, we have introduced
\begin{equation}
\gamma =\sqrt[4]{\frac{3}{10\left( a_{6}+\frac{f_{3}}{4}\right) }}\text{,}\label{dgamma}
\end{equation}
which carries the generalizing parameter $f_3$ explicitly.

Equation (\ref{eoma}) may be taken as an EoM inherent to (\ref{lqb}), with the potential now given by
\begin{equation}
U ( \left \vert \Psi \right \vert ) = \left\vert \Psi
\right\vert ^{2} \left ( 1-\left\vert \Psi \right\vert ^{4} \right ) \text{.}\label{lqb1n}
\end{equation}%
That is, the original quartic term is now replaced by a sixtic one. Even in this case, the model still supports an exact $Q$-ball solution (to be presented below).

In view of Eqs. (\ref{ncfx_ya}) and (\ref{dgamma}), Eq. (\ref{fo5oap}) can be written in a renormalized form, i.e.%
\begin{eqnarray}
\phi _{R}\left( \theta \right) &=&\gamma \Psi -\frac{\gamma ^{4}a_{5}}{15}\Psi
^{4}-\frac{4\gamma ^{4}a_{5}}{3}\Psi ^{2}\left\vert \Psi \right\vert
^{2}+3\gamma ^{4}a_{5}\left\vert \Psi \right\vert ^{4}-\frac{\gamma ^{5}}{24}\left(
a_{6}+\frac{5f_{3}}{4}\right) \Psi ^{5} 
\notag \\
&&-\frac{5\gamma ^{5}}{8}\left( a_{6}-%
\frac{3f_{3}}{4}\right)\Psi ^{3}\left\vert \Psi \right\vert ^{2}+\text{c.c.,}\label{rssucnn}
\end{eqnarray}%
where we have also implemented the minimal subtraction choice.

In summary, the oscillon/$Q$-ball relation still holds up to the fifth order. However, the oscillons now emerge from Eq. (\ref{eoma}). So, we argue that they belong to a different universality class (in comparison to the previous ones, which appear from Eq. (\ref{eom1})).


Note that $\gamma$ in Eq. (\ref{dgamma}) is real only for
\begin{equation}
 f_{3}>-4a_{6} \text{.}\label{rfop}
\end{equation}%
That is, also the fifth order RGPE leads to a restriction on the generalized parameter. As before, Eq. (\ref{rfop}) guarantees the validity of the oscillon/$Q$-ball relation (\ref{rssucnn}).

\textit{Effective example}. For illustration, we investigate a particular example. It is defined by the exotic $\phi^6$-potential, i.e.
\begin{equation}
V\left( \phi \right) =\frac{\phi ^{2}}{2}-\frac{\phi ^{6}}{6}
\label{ep6aa}\text{,}
\end{equation}%
which leads to $a_{5}=0$ and $a_{6}=1$, see Eq. (\ref{gg4n}).

The renormalized formula (\ref{rssucnn}) reduces to%
\begin{equation}
\phi _{R}\left( x,t \right) =\gamma \Psi -\frac{\gamma ^{5}}{24}\left(
1+\frac{5f_{3}}{4}\right) \Psi ^{5}-\frac{5\gamma ^{5}}{8}\left( 1-%
\frac{3f_{3}}{4}\right)\Psi ^{3}\left\vert \Psi \right\vert ^{2}+\text{c.c.,}\label{rssucnn2}
\end{equation}%
with
\begin{equation}
\gamma =\sqrt[4]{\frac{3}{10\left( 1+\frac{f_{3}}{4}\right) }}\text{,}\label{dgammann}
\end{equation}
see Eq. (\ref{dgamma}).

To seed the analytical oscillon, we observe that Eq. (\ref{eoma}) admits the periodic solution%
\begin{equation}
\Psi \left( x,t \right) =\frac{\sqrt{\lambda }e^{i\omega t}}{\sqrt{\cosh \left( 2\lambda
x\right) }}\text{,}  \label{cosh2}
\end{equation}%
which describes a single $Q$-ball positioned at the center of mass. We use it to replace $\Psi$ in Eq. (\ref{rssucnn2}), from which we assume the effective expression as the initial configuration. Then, we study the evolution numerically for $K\left( Y\right) =Y+\frac{f_3}{3}Y^3$.

\begin{figure*}[!ht]
\begin{center}
  \centering
    \includegraphics[{angle=0,width=16cm,height=8cm}]{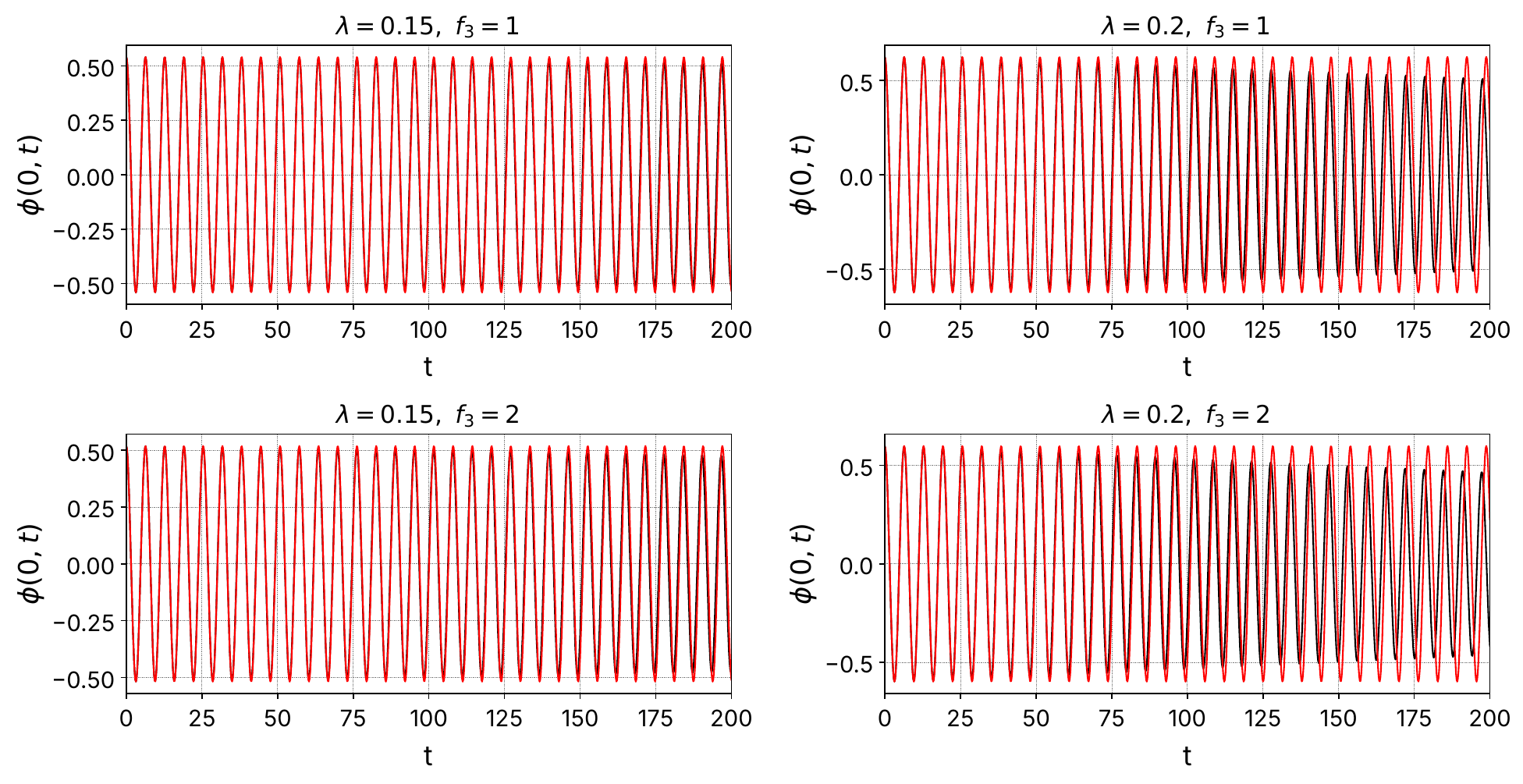}\label{B_phi6_01_005}
    \vspace{-0.5cm}
  \caption{Results for the exotic $\phi^6$-potential Eq. (\ref{ep6aa}). The numerical oscillon appears as the black line, while the renormalized (analytical) formula is represented by the red one. We have used $f_3=1$ (upper line) and $f_3=2$ (lower line), with $\lambda=0.15$ (left column) and $\lambda=0.2$ (right column).}
  \label{fig_phi6B}
\end{center}
\end{figure*}

In Fig. \ref{fig_phi6B}, we depict both analytical and numerical results. As in the previous universality class, the correspondence applies very well in the limit of small and moderate initial amplitudes.

The comparison becomes less accurate as the initial amplitude increases. In this case, no amplitude modulations occur. This absence indicates that our generalized oscillon possesses only one fundamental frequency. So, there is no reason to use a two $Q$-balls solution to seed the renormalized formula.

In fact, non-existence of a modulated behavior is intrinsically related to the novel universality class. In other words, it emerges from Eq. (\ref{eoma}) whose structure does not admit an approximation based on the complex sine-Gordon field. As a consequence, a two $Q$-balls solution cannot be consistently obtained for $\Psi$ in Eq. (\ref{rssucnn2}).

\section{Summary and perspectives} \label{secIII}

We have considered a $(1+1)$-dimensional theory that describes a single real scalar field. Its kinetic term was generalized to include non-canonical dynamics. In such a highly non-linear background, we have studied the oscillon/$Q$-ball relation via the Renormalization Group Perturbation Expansion (RGPE).

Specifically, we have assumed that the scalar-matter potential possesses a global minimum at $\phi=0$. In addition, the kinetic sector was enlarged via a generalizing function $K(Y)$, such that standard dynamics is recovered for $K(Y)=Y$.

First, we have applied a third order RGPE. As a result, we have obtained a renormalized oscillon written in terms of a $Q$-ball field in a non-trivial way. In other words, we have shown that a model with generalized kinematics still supports an oscillon/$Q$-ball relation despite its high nonlinearity.

We have checked the validity of our construction via the numerical exploration of two effective scenarios. In this sense, we have confirmed that our renormalized formula captures the evolution of a non-standard small-amplitude oscillon and also reproduces the main aspects of those amplitude modulations that take place for an excited initial state.

Additionally, we have clarified that generalized kinematics supports the oscillon/$Q$-ball relation even for the simplest $\phi^2$-potential. Also in this case, the analytical formula reproduces the behavior of a generalized numerical oscillon in the small-amplitude regime. 

We have applied a fifth order RGPE to deal with the case in which the original construction mutes, from which we have used the resulting oscillon/$Q$-ball relation to explore the exotic $\phi^6$-potential. We have verified that generalized oscillations develop no amplitude modulations even for highly excited initial states. This confirms that the oscillon/$Q$-ball connection now belongs to a different universality class.

Perspectives on novel works include the study of the oscillon/$Q$-ball relation in a model with multiple scalar fields. These fields normally interact via a crossed term in the potential. So, the implementation of the RGPE tends to be much more intricate. On the other hand, crossed influence is expected to take place, and they may lead to interesting novel aspects to be explored. This topic is under investigation, and positive results will be presented in a future contribution.


\section*{Acknowledgements}

We thank Fundação de Amparo à Pesquisa e ao Desenvolvimento Científico e Tecnológico do Maranhão (FAPEMA), Conselho Nacional de Desenvolvimento Científico e Tecnológico (CNPq), and Coordenação de Aperfeiçoamento de Pessoal de Nível Superior (CAPES) - Finance Code 001 (Brazilian agencies) for partial financial support. F. C. S. acknowledges financial support from the
PQ-C-12556/25 Produtividade Estaduais CNPq/FAPEMA program and CNPq Grant No. 402830/2023-7 and No. 420896/2025-2.



\end{document}